\documentclass[%
 reprint,
nofootinbib,
 amsmath,amssymb,
 aps,
 prl,
]{revtex4-2}
\usepackage{graphicx}
\usepackage{dcolumn}
\usepackage{bm}

\usepackage{svg}
\usepackage{ulem}
\usepackage{siunitx}
\usepackage{natbib}
\usepackage{comment}
\usepackage{xcolor}
\usepackage{cancel}

\begin{document}

\def \Kla#1{\left( #1 \right)}
\def \Klb#1{\left[ #1 \right]}
\def \KlB#1{\left| #1 \right|}
\def \Klz#1{\left< #1 \right>}
\def \Unit#1{{\thinspace\hbox{\rm #1}}}
\def \SCI#1#2{\hbox{$#1\cdot 10^{#2}$}}
\def \SCIe#1#2{\hbox{$#1\times 10^{#2}$}}
\def \deg{\hbox{$^{\circ}$}}
\def \eH#1{{{\rm e}^{\hbox{$#1$}}}}
\def \etal{{\it et al$.$}}
\def \eqref#1{(\ref{#1})}
\def \UnitHz{\Unit{s$^{-1}$}}
\def \Pn{P_\text{n}}
\def \Tn{T_\text{n}}
\def \Sone{{\vec{\sigma}^{\text{($1$)}}}}
\def \Sz{{\sigma_{n,z}}}
\def \Chi{\hbox{\rm X}}
\def \Chiq{\hbox{$\chi^2$}}
\def \squad{\hspace{0.5em}}

\title{Search for a new spin-dependent short-range interaction at the nanometer scale using Whispering Gallery States of neutrons}

\author{J.A. Pioquinto$^{1,2}$}
 \email{Corresponding author: jap7bd@virginia.edu}
\author{K. Schreiner$^{2,3,4,5}$ }
\author{S. Bae\ss{}ler$^{1,6}$ }
\author{V.V. Nesvizhevsky$^2$}
\author{F. Nez$^3$}
\author{S. Reynaud$^3$ }
\author{T. Saerbeck$^2$}
\author{A. Yu. Voronin$^7$}
\author{E. Widmann$^{4}$}
\affiliation{$^1$University of Virginia, Charlottesville, Virginia, USA}
\affiliation{$^2$Nuclear and Particle Physics, Institut Max von Laue - Paul Langevin, Grenoble, France}
\affiliation{$^3$Laboratoire Kastler Brossel, Sorbonne Universite, CNRS, ENS-Universite PSL, College de France, Paris, France}
\affiliation{$^4$Marietta Blau Institut, Austrian Academy of Sciences, Vienna, Austria}
\affiliation{$^5$Vienna Doctoral School in Physics, Vienna, Austria}
\affiliation{$^6$Oak Ridge National Laboratory, Oak Ridge, Tennessee, USA}
\affiliation{$^7$Rendall Lab, Koper, Slovenia}

\date{\today}

\begin{abstract}
New fundamental interactions are postulated in many extensions of the Standard Model (SM) of particle physics. The axion and axion-like particles are particularly interesting additions to the SM as viable dark matter candidates. The exchange of these particles between fermions gives rise to a new spin-dependent short-range interaction (SRI). We recently searched for a new SRI of this kind with a precision measurement of interference patterns generated by neutron whispering gallery states (WGS) of two polarizations. We significantly improved constraints on the coupling of an SRI to nucleons $g_sg_p$ for interaction ranges $\lambda_5$ between 40 nm and 1 µm. For example, we found $g_sg_p = -0.9\pm1.0\times10^{-13}$ for $\lambda_5=464$ nm, an improvement in sensitivity of over an order of magnitude from previous constraints.
\end{abstract}

\maketitle

\emph{Introduction}.---Fundamental interactions additional to gravitational, electromagnetic, weak and strong are predicted in many extensions of the Standard Model (SM). They can arise for various reasons: the existence of additional elementary particles, extra dimensions of space, dark matter, or dark energy \cite{Antoniadis2011}. The goal of high energy physics research is often to look for new particles that are just a bit heavier than what is known. Weakly interacting light bosons would need different detection techniques. We focus here on a specific class of such particles: pseudoscalar bosons (also called axion-like particles). Peccei \etal{} proposed the axion as a solution to the strong CP problem \cite{PecceiQuinn1977}, and axion-like particles in general are candidates for dark matter (Ref. \cite{IpserSikivie1983,ChadhaDay2022}). As Moody \etal{} noted \cite{MoodyWilczek1984}, a pseudoscalar boson $\phi$ can be exchanged between two fermions in only two possible ways: through a scalar vertex or through a pseudoscalar vertex. In the nonrelativistic limit (small fermion velocity and momentum transfer), a fermion coupling to $\phi$ via a scalar vertex acts as a monopole, and a fermion coupling to $\phi$ via a pseudoscalar vertex acts as a dipole. One of the three possible interaction potentials, and the only one relevant here, is the one with a pseudoscalar coupling with (dimensionless) coupling strength $g_{p}^{(1)}$ to fermion 1 of mass $m_1$ and a scalar coupling with (dimensionless) coupling strength $g_{s}^{(2)}$ to fermion 2. It can be written as
\begin{equation}
U_{\text CP}({\vec r})=\frac{g_{ p}^{(1)}g_{s}^{(2)}\Kla{\hbar c}^2}{8 \pi m_n c^2} \Sone\cdot \hat r\Klb{\frac{1}{r\lambda_5 }+\frac{1}{r^2}} \eH{-r/\lambda_5} \squad .
\label{eq:VCP_definition}
\end{equation}
Here, $\vec r$ is the separation of the polarized nucleon from the unpolarized one. The spin direction of fermion 1 is denoted $\Sone$. The range of this potential is given by $\lambda_5=\hbar c/m_\phi$, where $m_\phi$ is the mass of the pseudoscalar boson. Dobrescu \etal{} \cite{Dobrescu2006} extended the discussion to all possible interactions between fermions due to spin 0 or spin 1 exchange bosons, and in their language, Eq. \eqref{eq:VCP_definition} is obtained as a linear combination of the ninth and tenth potential interactions. We can take Eq. \eqref{eq:VCP_definition} as a parametrization of a new a new spin-dependent short-range interaction irrespective of its origin.

In this work, we are particularly interested in the interaction of a polarized neutron ($\textit{n}$) with an unpolarized mirror. Summing Eq.\eqref{eq:VCP_definition} over the nuclei of the mirror material, the extra potential $U_5(z)$ at the position of the $\textit{n}$ at a distance $z$ above the mirror with density $\rho$ is
\begin{equation}
U_5(z)= -g_{p}^{({n})}g_{s}^{({n})}  \frac{\hbar^2 \rho \lambda_5} {4m_{n}^2} \Klz{\Sz} e^{-|z|/\lambda_5}
\label{eq: SRI Potential}
\end{equation}
Here, $m_{n}$ is the mass of the $\textit{n}$, and $\Klz{\Sz}$ is its polarization along the $z$ axis. The superscript $^{({n})}$ on the coupling constants denotes that these are the couplings to the nucleons, taken as equal for the neutron and proton. From here on, the superscript will be suppressed.

We precisely measured the interference patterns generated by whispering gallery states (WGS) of $\textit{n}$ \cite{Nesvizhevsky2008, Cubitt2009, Nesvizhevsky2010, Rauch2010, Nesvizhevsky2010njf, Nesvizhevsky2010ufn,Nesvizhevsky2011crp, Protasov2014, Nesvizhevsky2025MagneticShift, Pioquinto2025WhisperingGallery,Ichikawa2025}. It's a particular case of whispering gallery (WG) known for waves of various nature \cite{Strutt, Rayleigh1914, Mie1908, Debey1909, Raman1921, Budden1962, Mabuchi1994, Liu1997, Oraevsky2002, Hyun2008, Chiasera2010, Albert2010, Mendis2010, Voronin2012, Reecht2013}, a curved mirror on which waves with a grazing incidence angle are reflected many times. By propagating a beam of polarized $\textit{n}$ along a WG, we can search for spin-dependent differences in these interference patterns to evaluate the effect of a spin-dependent interaction with the mirror. To increase the sensitivity and reliability of these measurements, we conducted a series of experiments, which are listed in the Data Availability section. This work extends the SM analysis presented in Ref. \cite{Schreiner2026} to a scenario that includes the aforementioned SRI as beyond-SM physics.

\begin{figure}
    \centering
    \includegraphics[width=0.95\linewidth]{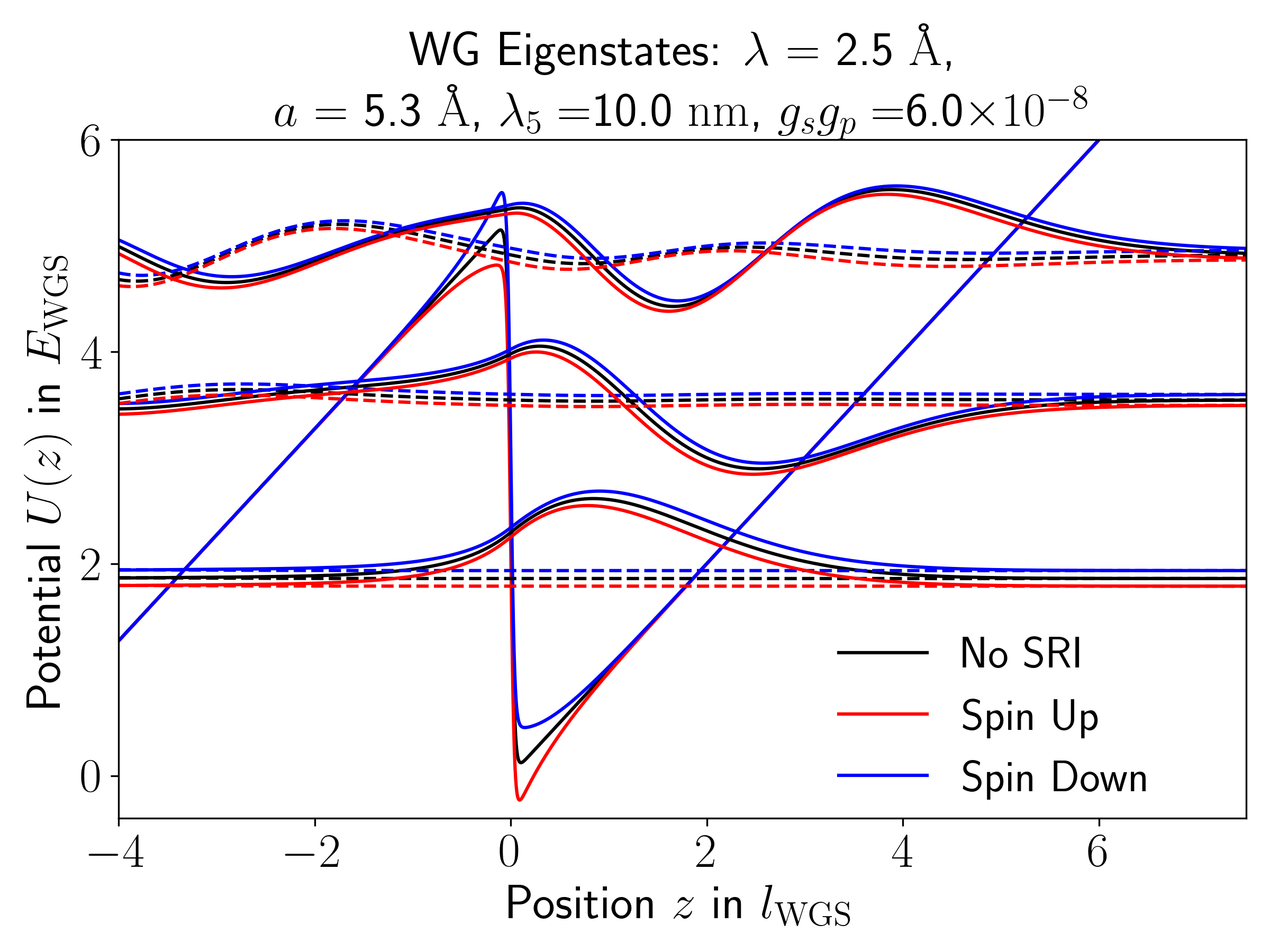}
    \caption{The black line shows the centrifugal plus the $\textit{n}$-mirror potential (the mirror surface is at $z=0$) and its first 3 quasi-stationary states. The effect of roughness is included, but small. The colored curves correspond to the potential and quasi-stationary states with a spin-dependent SRI in addition to the usual WG potential. The real (solid) and imaginary (dashed) parts of the eigenstates $\psi_n$ are depicted with an offset on the vertical axis corresponding to the real part of their eigenenergies. Each quantity is plotted in characteristic units (see Eq. \eqref{eq: l0 and e0}).} 
    \label{fig: Eigenstate}
\end{figure}

\emph{Theory}.--- For $\textit{n}$ with a velocity $v$ and an incidence angle $\alpha$ onto a cylinder of radius $R$, $\textit{n}$ can be confined along the WG by centrifugal acceleration $a_{\mathrm{WGS}}=v^2/R$ and the interaction of $\textit{n}$ with the mirror in the radial direction. For small perpendicular velocities, the $\textit{n}$-mirror interaction can be accurately described as a potential step with the height equal to the $\textit{n}$ optical potential $U_0$ \cite{Fermi1936, PhysRev.67.107, RevModPhys.23.287, PhysRev.85.621, PhysRev.83.721, PhysRev.89.490, Sears1978CJP, Sears1982} of the material. To account for
surface roughness, we model this potential step as diffuse rather than sharp using a Woods-Saxon potential \cite{PhysRev.95.577} with a diffuseness parameter $a$. 
The roughness slightly modifies both the energies and lifetimes of WGS. WGS survive very close to the surface, so it is convenient to use a reference frame co-rotating with the $\textit{n}$, in which the $\textit{n}$ wavefunction evolves with time in a one-dimensional potential linearly depending on $z$, like gravitation on the surface of the Earth; then we describe their position with their altitude above the surface $z = R - r$ where $r$ is radial coordinate. The spin-independent portion of the potential experienced by $\textit{n}$ in the WG is then
\begin{equation}
    U(z) = \frac{U_0}{1 + \exp(z/a)} + m\frac{v^2}{R}z.
    \label{eq: Potential}
\end{equation}
This potential and its respective wave functions and (1D) energy levels can be seen in Fig. \ref{fig: Eigenstate}. Pictured is also the spin-dependent potential $U(z) + U_5(z)$ and its eigenstates.

Another small spin-dependent portion of that potential is due to the magnetic field $\vec{B}$ which couples to the $\textit{n}$ by its magnetic moment $\vec{\mu}_n$, with $\mu_n \approx -1.913\mu_N$, which produces a potential energy $U_B^\pm=-\vec{\mu_n}\cdot\vec{B}\approx \mp \mu_n |\vec{B}|$ where $+$($-$) corresponds to spin up(down). The field needs to be sufficiently strong to guide $\textit{n}$ spin adiabatically and provide that the variation of the field is slower than $\textit{n}$'s Larmor precession frequency \cite{Majorana1932, Guettinger1932, vladimirskii1961magnetic}. $\vec{B}$ aligns the $\textit{n}$'s spin to be perpendicular to the mirror surface in order to distinguish the spin-dependent effects in Eq. \eqref{eq: SRI Potential}.

The potential energy in Eq. \eqref{eq: Potential} allows for eigenstates belonging to a continuum of real energy levels which enables the description of the time evolution of an arbitrary $\textit{n}$ wave packet entering the WG. However, it is computationally advantageous to calculate the time evolution as a discrete sum of quasi-stationary states \cite{BERGGREN1968265, GarciaCalderon1976, PhysRevLett.83.2867, PhysRevC.65.024608, PhysRevC.47.1903, deLaMadrid2005, GarciaCalderon2010} $\psi_n$ with complex energy levels $E_n$
\begin{equation}
    \psi(z,t)\approx \sum_n c_n \psi_n(z) e^{-\frac{iE_n t}{\hbar}}.
    \label{eq: resonance expansion}
\end{equation}
The quasi-stationary states $\psi_n(z)$ have outgoing boundary conditions which introduce a decaying term in their time evolution \cite{gamow_zur_1928, PhysRev.33.127, PhysRev.56.750, Zeldovich1961, Baz1969, PhysRevA.4.1782, PhysRevA.7.1288}. The amplitudes $c_n$ are determined by the initial wave function $\psi_0(z)$ such that $c_n = \int_{-\infty}^\infty \psi_0(z)\psi_n(z)dz$. Upon comparison to numerical simulations \cite{moyer2004numerov, Pioquinto2025WhisperingGallery}, we found the expansion in Eq. \eqref{eq: resonance expansion} to be sufficiently accurate for the long propagation times present in our experiment. 

The eigenstates with the potential Eq. \eqref{eq: Potential} are not exactly solvable for $a > 0$, however, for $a = 0$ they are and can be expressed in terms of the Airy functions $\text{Ai}(z), \text{ Bi}(z)$. To impose the outgoing wave boundary condition, it is useful to express the wave function for $z<0$ (inside the mirror), in terms of $\text{Ci}^-(z) = \text{Ai}(z) - i\text{Bi}(z)$. The function  $\text{Ci}^-(z)$ has the property that it is left-moving, that is, its probability current is purely negative, which satisfies the outgoing wave condition for the potential well in Fig. \ref{fig: Eigenstate}. Up to a normalization constant, the eigenstate of the $n^\text{th}$ energy level $E_n$ is
\begin{equation}
\psi^-_{n}(z) \propto
\begin{cases}
  \frac{\mathrm{Ci}^-((U_0 - E_n)/E_{\mathrm{WGS}})}{\mathrm{Ai}(-E_n/E_{\mathrm{WGS}})}\mathrm{Ai}(z/l_{\mathrm{WGS}} - E_n/E_{\mathrm{WGS}})  & z > 0 \\ 
  \mathrm{Ci}^-(z/l_{\mathrm{WGS}}+(U_0-E_n)/E_{\mathrm{WGS}}) &  z \leq 0 
\end{cases},
\label{eq: psi n}
\end{equation}
with characteristic length $l_{\mathrm{WGS}}$ and energy $E_{\mathrm{WGS}}$ scales
\begin{equation}
\begin{aligned}
l_{\mathrm{WGS}} = \left(\frac{ \hbar^2R}{2m^2v^2}\right)^{1/3}\approx 45~ \mathrm{nm}\cdot\left(\frac{\lambda}{5~\hbox{\AA}}\right)^{2/3}\\
E_{\mathrm{WGS}} = \left( \frac{\hbar^2mv^4}{ 2R^2}\right)^{1/3}\approx 10~ \mathrm{neV}\cdot\left(\frac{5~\hbox{\AA}}{\lambda}\right)^{4/3}.
\label{eq: l0 and e0}
\end{aligned}
\end{equation}
The energy levels are determined by the continuity of the derivative of Eq. \eqref{eq: psi n}.
Logarithmic perturbation theory \cite{DalgarnoLewis1955, PhysRevLett.42.1582, PhysRevA.20.2245, ImboSukhatme1984, Au1992, TKNandi_1996, leung1998qnm, PhysRevD.59.044034, Bandyopadhyay2002} is used to account for perturbative corrections to $\psi_n$ and $E_n$ when $a>0$ in Eq. \eqref{eq: Potential}.

\begin{figure}
    \centering
    \includegraphics[width=0.8\linewidth]{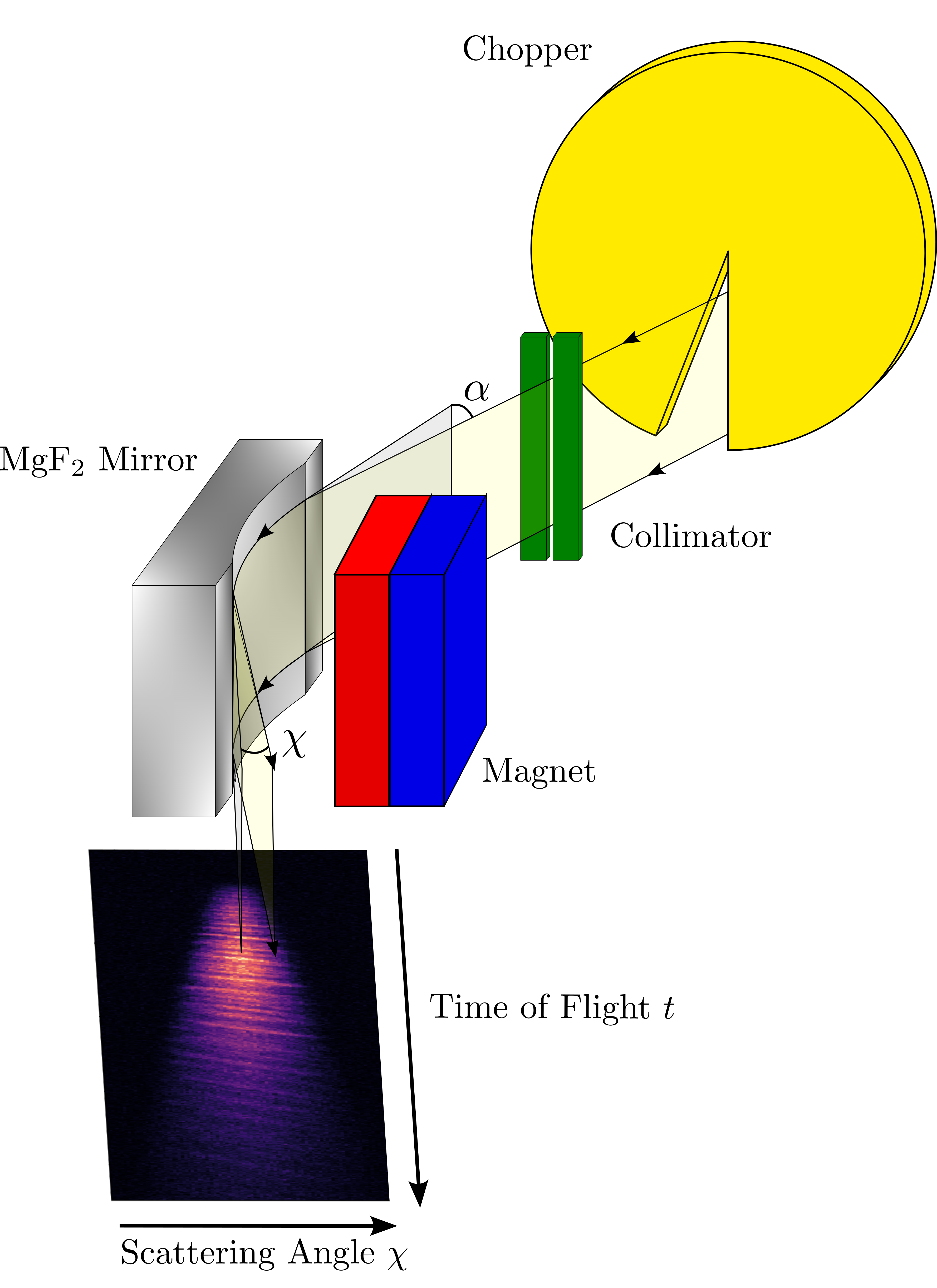}
    \caption{ 
    A schematic of the experimental set-up used to measure the interference patterns generated by WGS. A chopper enables the measurement the $\textit{n}$
    wavelength by ToF. A polarizer and spin flipper in the incoming beam select $\textit{n}$ of a desired spin-state to pass through the WG. Collimation slits determine the size and divergence properties of our beam. A magnet system fixed to the WG mirror maintains the $\textit{n}$ spin direction to be perpendicular to the mirror surface and provides a magnetic field gradient. A position sensitive detector measures the scattering angle of $\textit{n}$ 
    leaving the WG. 
    }
    \label{fig: setup}
\end{figure}

In our experiment, the WG used is a cylindrical cut of a $\text{MgF}_2$ single crystal with a radius of curvature $R \approx 30 \text{ mm}$, an angular size $\Theta \approx 40^\circ$, and surface diffuseness of $a = 5.3 \text{ \AA}$. This geometry can be seen in Fig. \ref{fig: setup}. The interference pattern measured in this experiment is proportional to the probability current of $\textit{n}$ after they propagate through and leave the WG towards a position sensitive detector. It can be shown \cite{nesvizhevsky2025gravitational} that the probability current at the detector is $j \propto |\tilde\psi(p_\perp, T)|^2$ where $p_\perp$ is the momentum perpendicular to the WG surface and $\tilde\psi(p_\perp, T)$ is the Fourier Transform of the position space wave function at the end of the WG $\psi(z, T)$ with propagation time $T = R\Theta/v$. 

\emph{Experimental setup and procedure}.--- We measured WG patterns of two spin states at the D17 reflectometer \cite{cubitt2002d17,saerbeck2018recent} at the Institut Laue Langevin (ILL) with a polarized cold $\textit{n}$ beam. A schematic of the set-up with is depicted in Fig. \ref{fig: setup}. A double-disk chopper enables the measurement of the WGS pattern as a function of velocity by the time-of-flight
(ToF) method \cite{Gutfreund:ah5004}. An S-bender polarizer then filters out a spin state, resulting in a beam polarization greater than $99\%$. The spin state is selected with an RF spin-flipper with an efficiency of $99.9\%$. Two vertical collimation slits prepare the beam size and divergence. The beam passes through a horizontal slit just before the 
WG entrance which cuts its size in the axial direction of the cylinder to $40 \text{ mm}$. The WG is oriented vertically so that gravity doesn't affect $n$'s motion perpendicular to the mirror surface. The mirror is rotated so that the beam enters the WG with an incidence angle $\alpha=-0.028(13)^\circ$ (the same sign as depicted in Fig. \ref{fig: setup}) with respect to the surface at the edge of the cylinder. 

Fixed above the mirror is a magnet constructed of stacks of $20\times20\times 10 \text{ mm}^3$ NbFeB magnets with a remanence of $B_r = 1.37 \text{ T}$ \cite{Schreiner2026}. In addition to pointing the $\textit{n}$'s spin towards (or away from) the mirror surface, the magnet generates a strong field gradient of $\partial_z|\vec{B}| \approx 20 \text{ T/m}$ along the WG's surface. A field gradient is also present along the trajectories of $\textit{n}$ entering and leaving the WG, shifting their incidence and scattering angles. The cumulative effect of these gradients is the addition of a spin-dependent ``effective" acceleration $\delta a_{\mathrm{WGS}}$ to the centrifugal acceleration. This has the effect of shifting the pattern in wavelength space by $\delta \lambda = -\frac{1}{2}\frac{m^2R}{h^2} \delta a_{\mathrm{WGS}}\lambda^3$ \cite{Schreiner2026}. The shift of the WGS is a new effect that can be used in experiments with gravitational quantum states (GQS) of $\textit{n}$ \cite{Nesvizhevsky2002, Baessler2009, Jenke2011, Ichikawa2014}, as well as GQS and WGS of atoms \cite{Killian2023, Killian2024} and exotic atoms \cite{Voronin:2011, Voronin2012, Crepin2019}, to measure the strength of external fields \cite{nesvizhevsky2025gravitational}. 

The gradient field from the magnet has a much larger length scale than the characteristic lengths of the WGS we are studying, so it appears as a linear potential. For $\lambda_5 \lesssim 1$ $\mathrm{\mu m}$  the SRI potential is distinct from the shift potential. But for $\lambda_5>>1$ $\mathrm{\mu m}$, the SRI potential Eq. \eqref{eq: SRI Potential} is approximately linear for $z>0$, producing an effect comparable to the magnetic shift. While fitting for $g_sg_p$ for all $\lambda_5$, the theoretical prediction and uncertainty of the shift $\delta a_{\mathrm{WGS}} = 3200(300)$ $\mathrm{m/s^2}$ (which agrees with our measurement \cite{Schreiner2026}) is used as a prior. This is helpful in distinguishing the two effects, in particular for the largest $\lambda_5$.

After $\textit{n}$ pass through the WG, they propagate towards a position sensitive $^3\text{He}$ detector with a resolution $2.2 \text{ mm}$ (FWHM) placed $3.1$ m away. The flight path between the exit of the WG is mostly enclosed in a vacuum tank to limit air scattering. The detector is placed at an angular position roughly corresponding to the angular size of the WG. Since we are only interested in the $\textit{n}$'s radial and azimuthal motion along the mirror, we integrate the signal on the detector over the axial direction of the mirror. 

The interference pattern was measured with $1.5$ days of data taking time. To reduce the sensitivity of our measurement of spin-dependent effects to shared systematics, both spin-states were measured. To remove quadratic drifts over time, the patterns were measured with the spin sequence of $+--+-++-$ \cite{yashchuk2009optimal} where $+,-$ corresponds to a spin-up (flipper off) and spin-down (flipper on) measurement of $5$ minutes (check number), respectively. For modeling the measured patterns and to fix a reference point for calculating the scattering angle, measurements of the beam without passing through the WG were measured for each spin-state. 

\emph{Analysis and Results}.---
A Bayesian approach is taken when fitting the measured interference pattern, see the appendix for details. The fit function is taken as the probability current at the detector surface weighted by the measured beam spectrum and convolved with the instrument's resolution function. The main contributions to the resolution come from the point-spread function (PSF) of the detector \cite{saerbeck2018recent}, the time resolution of the double-disk chopper \cite{Lairez2020}, and the divergence of the incident beam. Deviation the mirror's edges from the ideal orientation shown in Fig. \ref{fig: setup} also leads to a smearing of the pattern. Several auxiliary measurements were made during the experiment to measure theoretical inputs like the average incidence angle of the beam, the mirror's angular size, the background count rate, and the PSF. A measurement of the mirror's radius was made with a computer-generated hologram and a Zygo Fizeau interferometer. The results of the auxiliary measurements and their uncertainties inform the averages and widths of the priors, which are presumed to be Gaussian. 

\begin{figure}
    \centering
    \includegraphics[width=0.95\linewidth]{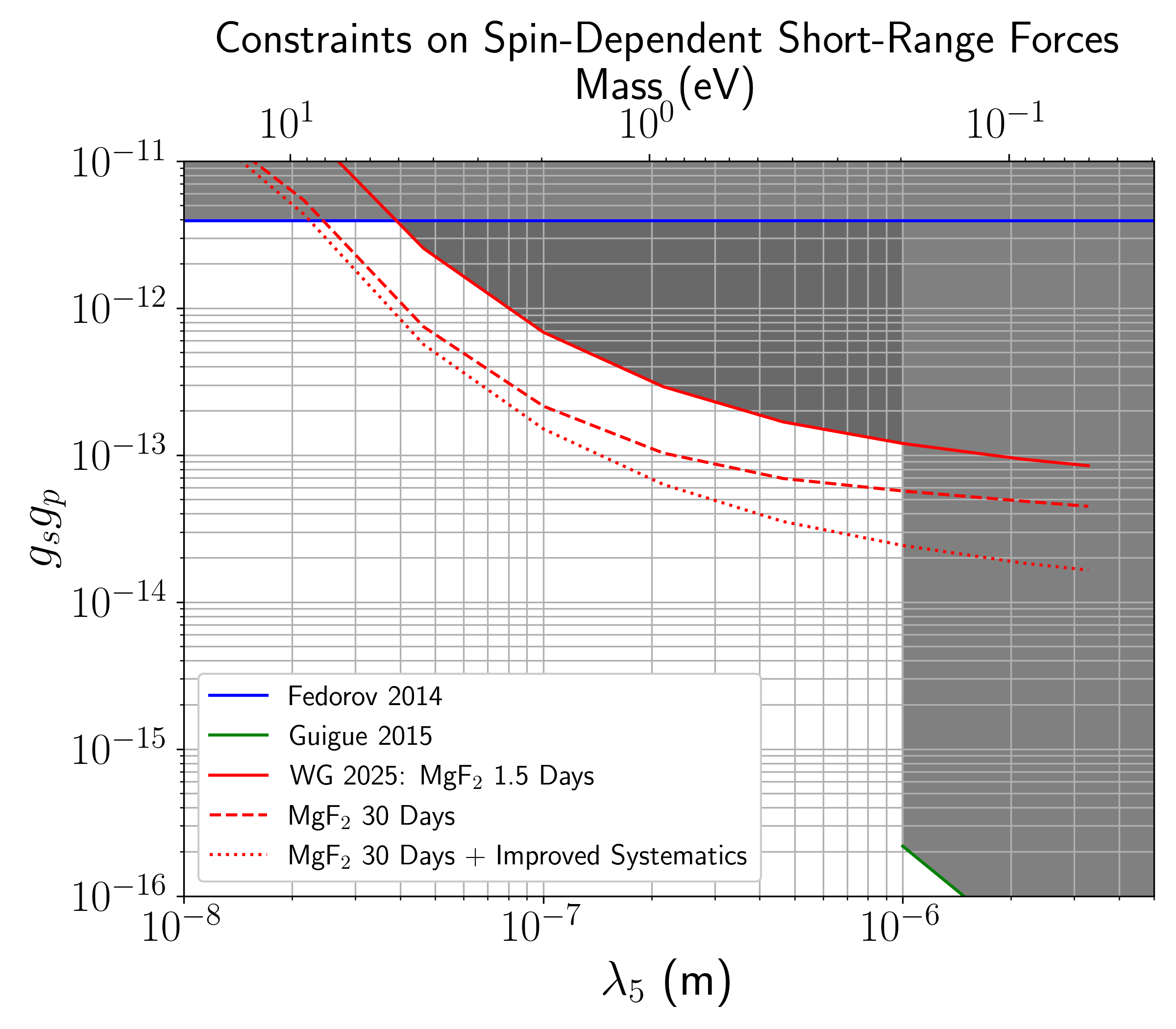}
    \caption{New constraints of $g_sg_p$ as a function of $\lambda_5$. Our constraint from our most recent experiment is marked with the solid red line. Improvements to this constraint with a $20$ times longer measurement time is shown with a dashed-red line. A 20 times longer measurement and the removal of systematic error from the magnetic shift results in the dotted red line. The blue line is the result from \cite{Fedorov2014} and the green line from \cite{Guigue2015}.}
    \label{fig: Constraint}
\end{figure}

An additional spin-dependent interaction was included into the model by adding Eq. \eqref{eq: SRI Potential} to Eq. \eqref{eq: Potential} and calculating the updated quasi-stationary states and energy levels. The new interaction is included with logarithmic perturbation theory up to first order, as before with the inclusion of roughness.  To fit the parameter $g_sg_p$ at a given $\lambda_5$, the first order Taylor expansion of the pattern was made with respect to $g_sg_p$ and was used as the fit function. Fits are then made with this function where we found $g_sg_p$ to be compatible with $0$. We were able to place upper limits on $g_sg_p$ with $90\%$ confidence using the fit results, which are presented with the solid red line in Fig. \ref{fig: Constraint}. 

The uncertainty $\sigma_{g_sg_p}$ on $g_sg_p$ used to place the limit is taken from the diagonal of the covariance matrix. This uncertainty comprises both statistical $\sigma_{g_sg_p, \mathrm{stat}}$ and systematic $\sigma_{g_sg_p, \mathrm{sys}}$ uncertainties in the way described in the appendix. For $\lambda_5 = 464$ nm, we found $g_sg_p = 0.9\pm1.0\times10^{-14}$ where $\sigma_{g_sg_p, \mathrm{stat}} = 9.5\times10^{-14}$ and  $\sigma_{g_sg_p, \mathrm{sys}} = 3.6\times10^{-14}$. The magnetic shift $\delta a_{\mathrm{WGS}}$ produced the main systematic error. The remaining parameters also contribute to $\sigma^2_{g_sg_p, \mathrm{sys}}$, but their mutual correlations necessitate the inclusion of covariance terms in the error propagation formula. These correlations arises between parameters that impact the pattern in similar ways and whose combined affects are constrained by the measured pattern. The covariance terms were found to cancel the contributions of these parameters to $\sigma_{g_sg_p, \mathrm{sys}}$. We could neglect effects from finite neutron beam polarization, magnetic field direction misalignment, and the Schwinger motional magnetic field.

It is possible to translate limits on new spin-independent forces that constrain $g_s$ \cite{Klim20,Snow22} in combination with an astrophysical bound on $g_p$ based on stellar cooling rates into a model-dependent limit on $g_s g_p$ at a level well below our bound \cite{Raff12}, where the assumption is that it is indeed the exchange of a pseudoscalar boson that causes the potential in Eq. \eqref{eq:VCP_definition}. A chameleon mechanism would invalidate astrophysical bounds on a spin-dependent short-range interaction \cite{Jain06}, and in this case, a new interaction can only be found or constrained by laboratory experiments such as this work \cite{Terr15}. Comparable limits on $g_sg_p$ to this work have also been found for coupling between nucleons and electrons \cite{Rong2018}.

We considered how the new constraint could improve with additional statistics and improved systematic knowledge. The improvement to statistical error was modeled by reducing the statistical variance by a factor $1/G$, where $G=20$ is the gain in counts relative to the latest measurement. The systematic improvement was imposed by supposing perfect knowledge of the magnetic shift and removing it as an error contribution. 

\emph{Conclusion}.---
Our new MgF$_2$ mirror allows us to create detailed interference patterns which can be described theoretically with high precision. We use this development to significantly improve the constraints for a new SRI for an interaction range on the order of 100~nm. At $\lambda_5=464$ nm, this improvement was of more than an order of magnitude where we measured $g_sg_p = -0.9\pm1.0\times10^{-13}$. Our current sensitivity is statistically limited, thus, we are planning significantly longer and more precise future measurements. Other optimizations are possible, like experimental resolution, denser mirror material, larger angular size of the mirror, etc. 

\emph{Acknowledgments} --- We thank all the members of the GRANIT and GRASIAN collaborations, as well as the D17 staff and members of the NPP group at ILL. JP and SB are supported by the National Science Foundation under grant PHY-2412782. JP was supported during the Summer of 2025 by The Beitchman Award for Innovative Graduate Student Research in Physics in honor of Robert V. Coleman and Bascom S. Deaver, Jr. FN was supported by CNRS-IRP GRASIAN. JP, KS, VN and EW are supported by AMADEUS under grant ”Measurements of whispering gallery states (WGS) of neutrons and atoms”.

\emph{Data availability statement}---.
Neutron experiments were
performed using D17 \cite{saerbeck2018recent}, PF1B \cite{Abele2006} and Super-ADAM \cite{Devishvili2018} instruments at the ILL: VN et al (2016)
doi:10.5291/ILL-DATA.3-15-85; (2018) doi:10.5291/ILLDATA.
3-15-90; (2018) doi:10.5291/ILL-DATA.3-15-
92; (2019) doi:10.5291/ILL-DATA.3-15-92; (2024)
doi:10.5291/ILL-DATA.3-15-101; (2025) 10.5291/ILLDATA.
DIR-388.

\bibliography{Refs}

\appendix

\emph{Fit Results}
We fit the spin-up $(+)$ and down $(-)$ interference pattern data sets $\mathcal{D}^\pm$ simultaneously by optimizing the posterior distribution
\begin{equation}
    p(\vec{\theta}^+,\vec{\theta}^-|\mathcal{D}^+,\mathcal{D}^-) \propto\mathcal{L}(\mathcal{D}^+|\vec{\theta}^+)\mathcal{L}(\mathcal{D}^-|\vec{\theta}^-) \pi(\vec{\theta}^+)\pi(\vec{\theta}^-)
    \label{eq: posterior}
\end{equation}
where $\mathcal{L}$ is the likelihood and $\pi(\vec{\theta}^+,\vec{\theta}^-)$ is the prior distribution on the fit parameters $\vec{\theta}^\pm$. The likelihood for each data set is taken to be a product of Poisson distributions for each time $t_i$ and position $x_i$ bin measured, so
\begin{equation}
    \mathcal{L}(\mathcal{D}^\pm|\vec{\theta}^\pm) = \prod_i \frac{f(x_i, t_i, \vec{\theta}^\pm)^{n^\pm_i} \exp{(-f(x_i, t_i, \vec{\theta}^\pm))}}{n^\pm_i!}
\end{equation}
where $f(x_i, t_i, \vec{\theta}^+)$ is the fit function, taken as the expectation of the Poisson distribution, and $n^+_i$ is the number of counts measured in the $i^\text{th}$ bin. The priors are taken to be Gaussian such that
\begin{equation}
    \pi(\vec{\theta}^\pm) = \prod_j \frac{1}{\varsigma^\pm_j \sqrt{2\pi}} \exp{\left(-\frac{1}{2} \left(\frac{\theta^\pm_j-\mu^\pm_j}{\varsigma^\pm_j}\right)^2 \right)}
    \label{eq: prior}
\end{equation}
where $\varsigma^\pm_j$ is the uncertainty of our guess $\mu^\pm_j$ of the parameter $\theta^\pm_j$ prior to the experiment. These initial parameters and their uncertainties are determined by prior measurements of D17, measurements of the WG mirror shape, and auxiliary measurements done during our experiment. To find the fit parameters, Newton's method was used to vary $\vec{\theta}^\pm$ to find the minimum of $-\log p(\vec{\theta}^+,\vec{\theta}^-|\mathcal{D}^+,\mathcal{D}^-)$. 
We make Laplace's approximation and take the inverse of the Hessian at the fit parameters as our covariance matrix. 

The function $f(x_i,t_i,\vec{\theta}^\pm$) used to fit the data is defined as
\begin{widetext}
\begin{equation}
    f(x_i, t_i, \vec{\theta}^\pm) = N^\pm \mathcal{R}(x_i - x', \lambda(t_i) - \lambda', \alpha-\alpha')*n^\pm(\lambda') j(x', \lambda', \alpha') + B^\pm.
    \label{eq: Fit Function}
\end{equation}
\end{widetext}
The term $j$ is the probability current flowing out of the WG and into the detector. The wavelength distribution of the beam, denoted as $n^\pm(\lambda)$, acts as a weight to the probability current. It was measured separately for both spin directions and these measured distributions are used in our model. The resolution function of the instrument is  $\mathcal{R}$ and the operation``$*$" should be interpreted as a convolution. The resolution includes the point-spread function of the detector \cite{saerbeck2018recent}, the wavelength resolution of the ILL system \cite{Gutfreund:ah5004}, and the distribution of incidence angles at the WG entrance. This is taken to be a top hat function centered at $\alpha$ with a width corresponding to the beam divergence $2.7\times10^{-4} \text{ rad}$. The vector $\vec{\theta}^\pm$ accounts for all of the fit parameters used in Eq. \eqref{eq: Fit Function}.

\begin{figure}[h]
    \includegraphics[width=1.1\linewidth]{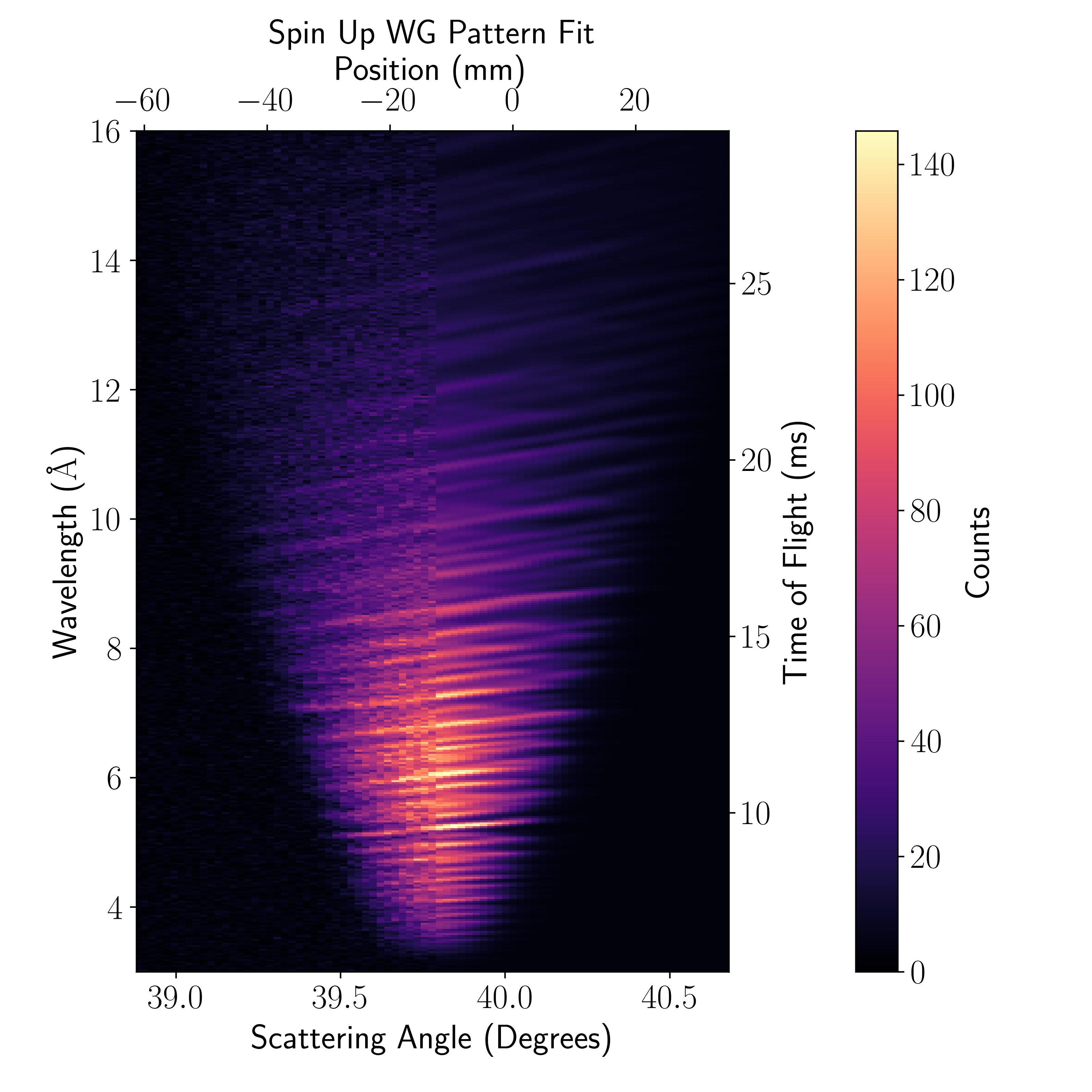}
    \caption{The left half is a measured WG pattern collected with the spin-up $\textit{n}$ and the right half is a fit to the data. The ToF is related to the $\textit{n}$ wavelength. The position refers to the location the $\textit{n}$ was measured on the detector, and with the angular position of the detector, is related to the scattering angle of the particle. }
    \label{fig: Data vs Fit}
\end{figure}

\emph{Calculation of Systematic Uncertainties} 

To calculate the contributions to the error on $g_sg_p$, we analyze the Hessian matrix $\mathbf{H}$ at the optimum of the posterior distribution. For notational simplicity, we denote the posterior $p$ defined in Eq. \eqref{eq: posterior} as $p(g_sg_p, \vec{\vartheta})$ where $\vartheta$ includes the elements of both $\vec{\theta}^+$ and $\vec{\theta}^-$. It's useful to write the prior distribution in Eq. \eqref{eq: prior} as 
\begin{equation}
    \pi(g_sg_p, \vec{\vartheta}) \propto \exp\left(-\frac{1}{2}(\vec{\vartheta}-\vec{\mu})^T\mathbf{\Sigma}^{-1}_{\vec{\vartheta}\vec{\vartheta}}(\vec{\vartheta}-\vec{\mu})\right),
    \label{eq: prior gsgp}
\end{equation} 
where $\Sigma_{\vec{\vartheta}\vec{\vartheta}}$ is a diagonal matrix with the element in the $i^\mathrm{th}$ row/column equal to the variance $\varsigma_i^{2}$ of the $i^{\mathrm{th}}$ parameter $\vartheta_i$. Note that we will presume no prior knowledge of $g_sg_p$, so its does not appear in Eq. \eqref{eq: prior gsgp}.

The parameters $\hat{g_sg_p},\vec{\hat{\vartheta}}$ which best fit the data are those which maximize $p(g_sg_p, \vec{\vartheta})$, or equivalently, minimize $\mathcal{P}(g_sg_p, \vec{\vartheta}) = -\log{p(g_sg_p,\vec{\vartheta})}$. That is, they satisfy the condition $\nabla_{g_sg_p,\vec{\theta}}\mathcal{P}(g_sg_p, \vec{\theta})|_{\hat{g_sg_p}, \vec{\hat{\theta}}} = \vec{0}$. Up to second order, 
 \begin{equation}
 \begin{aligned}
     \mathcal{P}(g_sg_p, \vec{\vartheta}) = \mathcal{P}(\hat{g_sg_p},\vec{\hat{\vartheta}}) &+ \delta g_sg_p \vec{H}_{g_sg_p\vec{\vartheta}}^T\vec{\delta \vartheta} \\ &+ \frac{1}{2}H_{g_sg_p g_sg_p}\delta g_sg_p^2 \\ &+ \frac{1}{2}\delta\vec{\vartheta}^T(\mathbf{H}_{\vec{\vartheta}\vec{\vartheta}}+\mathbf{\Sigma}_{\vec{\vartheta}\vec{\vartheta}}^{-1}) \delta \vec{\vartheta},
     \label{eq: negative log likelihood}
     \end{aligned}
 \end{equation}
 where $\delta g_sg_p = g_sg_p-\hat{g_sg_p}$ and $\delta \vec{\vartheta} = \vec{\vartheta} - \vec{\hat{\vartheta}}$. The Hessian $\mathbf{H}$ is decomposed into submatricies such that 
\begin{equation}
    \mathbf{H} = 
    \begin{pmatrix}
        H_{g_sg_pg_sg_p} & \vec{H}_{\vec{\vartheta}g_sg_p}^T \\
        \vec{H}_{\vec{\vartheta} g_sg_p} & \mathbf{H}_{\vec{\vartheta},\vec{\vartheta}}+\mathbf{\Sigma}_{\vec{\vartheta}\vec{\vartheta}}^{-1}
    \end{pmatrix}.
\end{equation} 
 This expansion essentially approximates the posterior as a gaussian with its center at the fit parameters and its covariance matrix as $\mathbf{V}=\mathbf{H}^{-1}$. It will be useful to decompose $\mathbf{V}$ into submatrices also, such that
 \begin{equation}
    \mathbf{V} = 
    \begin{pmatrix}
        \sigma^2_{g_sg_p} & \vec{V}_{\vec{\vartheta}g_sg_p}^T \\
        \vec{V}_{\vec{\vartheta} g_sg_p} & \mathbf{V}_{\vec{\vartheta},\vec{\vartheta}}
    \end{pmatrix}.
    \label{eq: covariance matrix}
\end{equation} 

 As $g_sg_p$ is our parameter of interest, we are ultimately interested in its variance $\sigma_{g_sg_p}^2$. This element can be expressed as the inverse of the Schur complement $\mathbf{H}/\mathbf{H}_{\vec{\vartheta}\vec{\vartheta}}$, which is
 \begin{equation}
     \sigma_{g_sg_p}^2 = \left[H_{g_sg_pg_sg_p}-\vec{H}_{\vec{\vartheta}g_sg_p}^T(\mathbf{H}_{\vec{\vartheta}\vec{\vartheta}}+\mathbf{\Sigma}_{\vec{\vartheta}\vec{\vartheta}}^{-1})^{-1}\vec{H}_{\vec{\vartheta}g_sg_p}\right]^{-1}.
     \label{eq: exact variance 1}
 \end{equation}
 The covariance matrix of the nuisance parameters $\vec{\vartheta}$ can be written in a similar way, as
 \begin{equation}
    \mathbf{V}_{\vec{\vartheta}\vec{\vartheta}}=\left[(\mathbf{H}_{\vec{\vartheta}\vec{\vartheta}}+\mathbf{\Sigma}_{\vec{\vartheta}\vec{\vartheta}}^{-1}) -\vec{H}_{\vec{\vartheta}g_sg_p}H^{-1}_{g_sg_pg_sg_p}\vec{H}_{\vec{\vartheta}g_sg_p}^T\right]^{-1}.
 \end{equation}

It's useful now to apply $\partial/\partial g_sg_p$ to Eq. \eqref{eq: negative log likelihood} and using the condition $\nabla_{g_sg_p,\vec{\vartheta}} \mathcal{P}|_{\hat{g_sg_p},\vec{\hat{\vartheta}}}=\vec{0}$, we find 
\begin{equation}
    \delta g_sg_p = \left(-H_{g_sg_pg_sg_p}^{-1} \vec{H}_{g_sg_p\vec{\vartheta}}^T\right)\vec{\delta \vartheta}
\end{equation}
from which we can identify the matrix acting on $\vec{\delta\vartheta}$ as the Jacobian
\begin{equation}
    \nabla^T_{\vec{\vartheta}}g_sg_p = -H_{g_sg_pg_sg_p}^{-1} \vec{H}_{g_sg_p\vec{\vartheta}}^T.
    \label{eq: Jacobian}
\end{equation}
We can then rewrite Eq. \eqref{eq: exact variance 1} as
\begin{widetext}
\begin{equation}
    \begin{aligned}
     \sigma_{g_sg_p}^2 &= 
     H^{-1}_{g_sg_pg_sg_p} +  \frac{\vec{H}_{\vec{\vartheta}g_sg_p}^T}{H_{g_sg_pg_sg_p}}\left[(\mathbf{H}_{\vec{\vartheta}\vec{\vartheta}}+\mathbf{\Sigma}_{\vec{\vartheta}\vec{\vartheta}}^{-1}) -\vec{H}_{\vec{\vartheta}g_sg_p}H^{-1}_{g_sg_pg_sg_p}\vec{H}_{\vec{\vartheta}g_sg_p}^T\right]^{-1}\frac{\vec{H}_{\vec{\vartheta}g_sg_p}}{H_{g_sg_pg_sg_p}} \\
     & = H^{-1}_{g_sg_pg_sg_p} + (\nabla^T_{\vec{\vartheta}}g_sg_p)\mathbf{V}_{\vec{\vartheta}\vec{\vartheta}} (\nabla_{\vec{\vartheta}}g_sg_p) \\
     &= \sigma_{g_sg_p, \mathrm{stat}}^2 + \sigma_{g_sg_p, \mathrm{sys}}^2
\end{aligned}
    \label{eq: variance}
\end{equation}
\end{widetext}
where the Woodbury identity was applied to yield the first equality. In the second equality we used the definitions of the Jacobian and $\mathbf{V}_{\vec{\vartheta}\vec{\vartheta}}$. In the third, we defined the statistical uncertainty as
\begin{equation}
    \sigma_{g_sg_p,\mathrm{stat}}=\sqrt{H_{g_sg_pg_sg_p}^{-1}}
    \label{eq: stat uncertainty}
\end{equation}
and the systematic uncertainty as 
\begin{equation}
\begin{aligned}
    \sigma_{g_sg_p, \mathrm{sys}} &=\sqrt{(\nabla^T_{\vec{\vartheta}}g_sg_p)\mathbf{V}_{\vec{\vartheta}\vec{\vartheta}} (\nabla_{\vec{\vartheta}}g_sg_p)} \\
    &= \sqrt{\sum_{i, j} \frac{\partial g_sg_p}{\partial \vartheta_i}\frac{\partial g_sg_p}{\partial \vartheta_j}\mathbf{V}_{\vartheta_i \vartheta_j}}
\end{aligned}
\end{equation}
which is the usual propagation of uncertainty formula.

\end{document}